\documentclass[11pt,letterpaper]{article}
\usepackage[utf8]{inputenc}
\usepackage[margin=1.08in]{geometry}
\usepackage{amsmath,amssymb,amsthm,mathtools}
\usepackage{microtype}
\usepackage{booktabs,tabularx,float}
\usepackage[shortlabels]{enumitem}
\usepackage{url,xcolor}
\definecolor{navy}{RGB}{0,0,128}
\usepackage[unicode,colorlinks=true,allcolors=navy,bookmarksnumbered=true]{hyperref}
\usepackage{bookmark,aliascnt}
\hypersetup{
  pdftitle={Quantum Sparsification for Exact Single-Failure Strong Connectivity},
  pdfauthor={Wanhee Lee; Chenglin Fan},
  pdfsubject={Quantum algorithms for strong connectivity under failures},
  pdfkeywords={Quantum algorithms, directed graphs, strong connectivity, fault tolerance, sparse certificates, dominator trees, loop-nesting trees}}
\setlist[enumerate]{leftmargin=*,itemsep=1pt,topsep=3pt,parsep=0pt}
\floatstyle{ruled}
\newfloat{algorithm}{ht}{loa}
\floatname{algorithm}{Algorithm}

\newtheorem{definition}{Definition}
\newcommand{\paperstatement}[2]{\newaliascnt{#1}{definition}\newtheorem{#1}[#1]{#2}\aliascntresetthe{#1}}
\paperstatement{theorem}{Theorem}
\paperstatement{proposition}{Proposition}
\paperstatement{lemma}{Lemma}
\paperstatement{corollary}{Corollary}
\ifdefined\pdfglyphtounicode
  \IfFileExists{glyphtounicode-cmex.tex}{\input{glyphtounicode-cmex.tex}}{}
  \pdfglyphtounicode{mapsto}{21A6}
\fi
\makeatletter
\renewcommand{\@fnsymbol}[1]{\ensuremath{\ifcase#1\or\ast\or\dagger\or\ddagger\else\@ctrerr\fi}}
\makeatother
\title{\bfseries Quantum Sparsification for Exact Single-Failure Strong Connectivity}
\author{Wanhee Lee\thanks{Department of Computer Science and Engineering, Seoul National University, Seoul 08826, South Korea. \href{mailto:wanhee04@snu.ac.kr}{\texttt{wanhee04@snu.ac.kr}}}
\and Chenglin Fan\thanks{Department of Computer Science and Engineering, Seoul National University, Seoul 08826, South Korea. \href{mailto:fanchenglin@snu.ac.kr}{\texttt{fanchenglin@snu.ac.kr}}}}
\date{}
\let\standardtitle\maketitle
\renewcommand{\maketitle}{\pagenumbering{roman}\standardtitle\thispagestyle{empty}}
\AfterEndEnvironment{abstract}{\clearpage\pagenumbering{arabic}}
\AtBeginEnvironment{thebibliography}{\small}
\AtBeginEnvironment{algorithm}{\small}

\newcommand{\backmatterbreak}{\par}

\newcommand{\Ot}{\widetilde O}
\newcommand{\SCC}{\operatorname{SCC}}
\newcommand{\sdom}{\operatorname{sdom}}
\newcommand{\idom}{\operatorname{idom}}
\newcommand{\LCA}{\operatorname{LCA}}
\newcommand{\LoopWitness}{\textnormal{\textsc{LoopWitness}}}
\newcommand{\out}{\operatorname{out}}
\newcommand{\inn}{\operatorname{in}}
\newcommand{\norm}[1]{\left\lVert#1\right\rVert}
\begin{document}
\maketitle
\begin{abstract}
We give a quantum algorithm for exact single-failure strong-connectivity sparsification in directed graphs. A strongly connected component is a maximal nonempty set of mutually reachable vertices. For a graph with $n$ vertices and $m$ edges, we construct a spanning subgraph with $O(n)$ edges that preserves the component partition after deleting any one vertex or any one edge. The algorithm takes expected $\widetilde O(n+\sqrt{nm})$ time. With high probability, the certificate is correct simultaneously for all failures. The known classical construction takes $O(n+m)$ time. Our bound gives a polynomial speedup when $m=\Theta(n^{1+\varepsilon})$ for any fixed $0<\varepsilon\le1$. We assume access in quantum superposition to incoming and outgoing adjacency arrays and to working memory.

The construction has two algorithmic components. The first computes dominator trees within the same time bound. A vertex dominates another if every path from a designated root to the latter passes through the former. Our algorithm reformulates the classical Lengauer--Tarjan recurrence for quantum minimum finding. It evaluates tree-path minima without changing shared memory during each search. The searches also return original edges that preserve dominators in a subgraph.

The second component, \emph{LoopWitness}, constructs the loop-nesting tree associated with a depth-first search tree. Its loop sets record strong connectivity within depth-first subtrees. Two searches, one from a random pivot and one towards it, reveal an entire path in the unknown loop-nesting tree. After removing this path, we treat each remaining subtree and each path vertex as a block. We keep one edge per nonpivot block from each search tree and recurse within the subtrees. In total, $O(n)$ edges preserve all loop sets.

Within each original component, additional edges preserve the effect of an edge deletion on reachability from the chosen root. The resulting certificate has $O(n)$ edges. Applying the sensitivity preprocessing of Georgiadis, Italiano, and Parotsidis preserves the total time bound. On graph families ranging from sparse to dense, we prove an $\Omega(\sqrt{nm})$ quantum query lower bound both for computing dominator trees and for counting the components after one designated vertex deletion. The counting problem also requires $\Omega(m)$ randomised classical queries.
\end{abstract}
\clearpage

\section{Introduction}
\label{sec:intro}\label{main-start}
A \emph{strongly connected component} (SCC) of a directed graph is a maximal nonempty set of vertices in which each vertex can reach every other by following directed edges. Deleting a single vertex or edge can split one SCC into many components. The original SCC partition does not determine the partitions after these deletions. Georgiadis, Italiano, and Parotsidis (GIP)~\cite{gip} solve these sensitivity problems in $O(n+m)$ preprocessing time, where $n$ and $m$ are the numbers of vertices and edges. They also construct an $O(n)$-edge subgraph preserving every component partition after a single deletion~\cite[Theorem 9.1]{gip}. Our quantum algorithm constructs such a subgraph in expected $\Ot(n+\sqrt{nm})$ time. The gain increases with graph density: for $m=\Theta(n^{1+\varepsilon})$ and fixed $0<\varepsilon\le1$, the classical bound is $O(n^{1+\varepsilon})$ and ours is $\Ot(n^{1+\varepsilon/2})$. Thus the construction gives a polynomial speedup on these nonsparse graphs. For $m=O(n)$, both bounds are linear up to logarithmic factors.

Our contributions are two quantum constructions. The first computes a dominator tree, which records the vertices required on paths from a chosen start vertex, called the root. The second, \LoopWitness, uses \emph{depth-first search} (DFS), which recursively explores unvisited outgoing neighbours. The discovery edges form the DFS tree. The \emph{loop set} of a vertex is its SCC within its DFS subtree. \LoopWitness{} constructs the loop-nesting tree that records inclusion among these sets.

To avoid scanning the whole graph, we run two searches, one from a random pivot and one towards it. They reveal the path from the root to the pivot in the unknown tree and certify all loop sets along it. We recurse on the disjoint subtrees left by removing this path. Together with dominator and edge-failure witnesses, the retained edges meet GIP's preservation criterion (Proposition~\ref{prop:gip}) and already have linear size.

\subsection{Problems and results}
Let $G=(V,E)$ be a \emph{simple} directed graph: $V$ is its labelled vertex set, and $E$ contains at most one edge for each ordered pair of distinct vertices. Write $n=|V|$ and $m=|E|$. An edge $(u,v)$ is directed from $u$ to $v$. A directed path follows these orientations. A vertex reaches itself by a path of length zero. Write $\SCC(F)$ for the partition of a graph $F$ into SCCs, and $\kappa(F)=|\SCC(F)|$. The empty graph has zero components. A vertex failure deletes the vertex and its incident edges. An edge failure deletes that edge. Write $F-f$ for the resulting graph, with $F-\varnothing=F$.

\begin{definition}[Exact single-failure SCC certificate]
A spanning subgraph $C=(V,E_C)$, where $E_C\subseteq E$, is a certificate if
\begin{equation}
\label{eq:certificate}
\SCC(C-f)=\SCC(G-f)\qquad
\text{for every }f\in\{\varnothing\}\cup V\cup E.
\end{equation}
Deleting an original edge absent from $C$ leaves $C$ unchanged.
\end{definition}

The notation $\Ot$ suppresses factors polynomial in $\log(n+2)$. Both theorems below use the access model of Section~\ref{sec:model}: incoming and outgoing adjacency arrays and current working tables can be queried in quantum superposition. The time bounds include logical memory operations and writing the output. Constructing reverse lists from an outgoing-only input is not included.

\begin{theorem}[Quantum certificate construction]
\label{thm:main}
For every fixed $\alpha>0$, an exact single-failure SCC certificate with $O(n)$ edges can be constructed in expected $\Ot(n+\sqrt{nm})$ time using $\Ot(n)$ working words. With probability at least $1-(n+2)^{-\alpha}$, its guarantee holds simultaneously for every failure in~\eqref{eq:certificate}.
\end{theorem}

The dominator algorithm also applies to directed graphs that need not be strongly connected. In a graph with root $r$ reaching every vertex, $u$ \emph{dominates} $v$ if every $r$-to-$v$ path contains $u$. The \emph{dominator tree} is the tree rooted at $r$ whose root-to-$v$ tree path consists exactly of the vertices that dominate $v$~\cite{lt}.
\begin{theorem}[Quantum dominator construction]
\label{thm:domintro}
For an $n$-vertex, $m$-edge directed graph with a root reaching every vertex, its dominator tree can be computed in expected $\Ot(n+\sqrt{nm})$ time using $O(n)$ working words. For every fixed $\alpha>0$, the answer is correct with probability at least $1-(n+2)^{-\alpha}$. The algorithm also returns at most $2(n-1)$ original edges whose spanning subgraph has the same dominator tree.
\end{theorem}

\begin{figure}[ht]
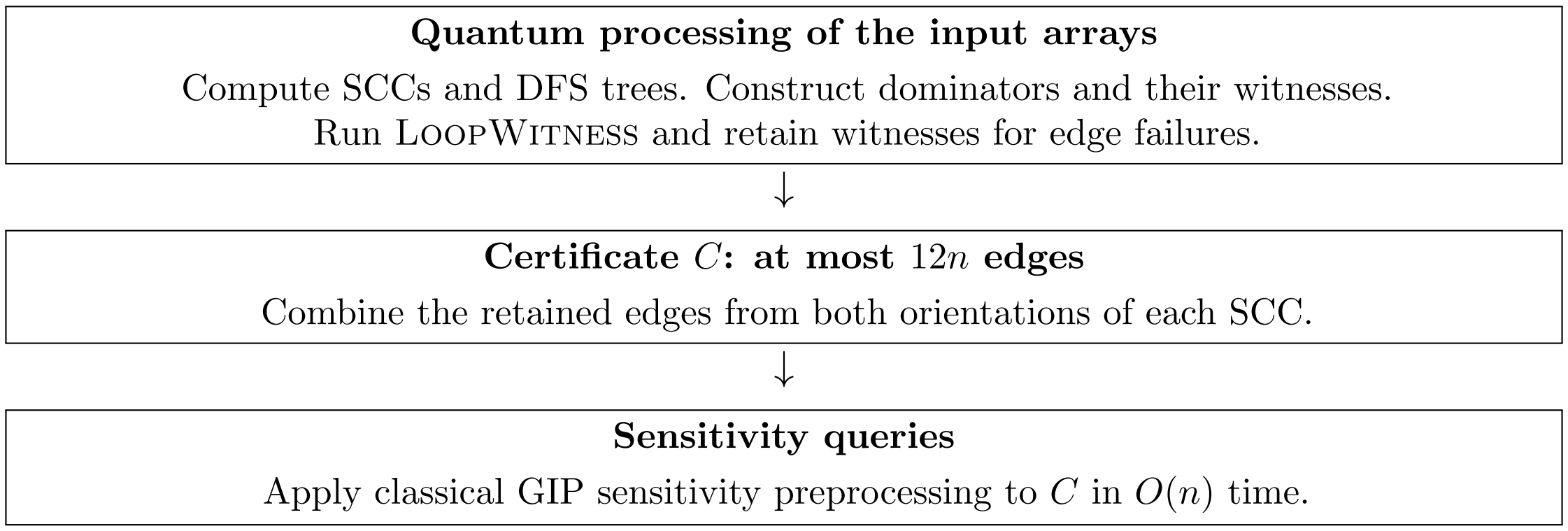

\centering
\begin{tabular}{@{}c@{}}
\fbox{\begin{minipage}{.90\linewidth}\centering\small
\textbf{Quantum processing of the input arrays}\\[3pt]
Compute SCCs and DFS trees. Construct dominators and their witnesses.\\
Run \LoopWitness{} and retain witnesses for edge failures.
\end{minipage}}\\[4pt]
$\downarrow$\\[4pt]
\fbox{\begin{minipage}{.90\linewidth}\centering\small
\textbf{Certificate $C$: at most $12n$ edges}\\[3pt]
Combine the retained edges from both orientations of each SCC.
\end{minipage}}\\[4pt]
$\downarrow$\\[4pt]
\fbox{\begin{minipage}{.90\linewidth}\centering\small
\textbf{Sensitivity queries}\\[3pt]
Apply classical GIP sensitivity preprocessing to $C$ in $O(n)$ time.
\end{minipage}}
\end{tabular}
\caption{The quantum stages take expected $\Ot(n+\sqrt{nm})$ time. The certificate preserves all single-failure SCC partitions. Sensitivity preprocessing uses only $C$.}
\label{fig:pipeline}
\end{figure}

Figure~\ref{fig:pipeline} shows how the constructions in Sections~\ref{sec:dominators} and~\ref{sec:loop} produce a certificate in Section~\ref{sec:assembly}. On explicit families with $m=\Omega(n)$, Section~\ref{sec:lower} proves matching quantum query lower bounds up to logarithmic factors for both theorems. Even counting SCCs after one designated vertex deletion requires $\Omega(\sqrt{nm})$ quantum queries and $\Omega(m)$ randomised classical queries.

\subsection{Relation to previous work}
Quantum DFS and SCC algorithms already avoid inspecting every adjacency entry~\cite{furrow,booth}. We use quantum DFS as a component, including in a two-pass SCC computation. For dominators, we use Lengauer and Tarjan's classical characterisation~\cite{lt}, but evaluate its minima through tree-path queries that leave stored data unchanged. This lets us evaluate predecessor candidates in superposition during minimum finding (Section~\ref{sec:dominators}). The witnesses for dominators are classical~\cite[Section 6.2]{gt}. Theorem~\ref{thm:domintro} also gives a subroutine for single-source reachability after one vertex failure. Suppose $r$ reaches every vertex. For distinct $r,u,v$, deleting $u$ makes $v$ unreachable from $r$ exactly when $u$ is an ancestor of $v$ in the dominator tree rooted at $r$.

Loop-nesting trees are classical~\cite{tarjan76,gip}. The classical loop algorithms used by GIP search incoming edges and merge vertex sets during the computation~\cite{fgmt,gip}. Replacing these searches by quantum searches would still require a bound on their total cost as the sets change. \LoopWitness{} instead finds and removes a path in the unknown tree. Its recursive calls act on disjoint vertex sets at each depth, and its depth bound limits the total work.

Chakraborty and Choudhary~\cite[Lemma 9]{cc} gave a polynomial-time construction of a subgraph with at most $2n$ edges preserving the SCC partition of every induced prefix of a given vertex order. They apply it to a single edge failure~\cite[Theorem 10]{cc}. In Section~\ref{sec:loop}, the prefixes of each recursive set $K$ in decreasing DFS preorder induce exactly the threshold graphs $F_b(K)$. Our contribution is to achieve this guarantee for decreasing DFS preorder within the quantum time bound. The key is to certify a whole path at once (Lemmas~\ref{lem:path}--\ref{lem:witness}).

Apers and de Wolf~\cite{adw} preserve approximate properties of undirected graphs. Our certificate preserves the exact directed SCC partitions simultaneously for all failures in~\eqref{eq:certificate}. Can quantum search also speed up the construction of sparse certificates for multiple simultaneous failures?

\section{Preliminaries and classical results}
\label{sec:prelim}
\subsection{Access model and original-degree accounting}
\label{sec:model}
For every vertex $v$, its outgoing degree $d_G^+(v)$ (the number of edges leaving $v$) and incoming degree $d_G^-(v)$ (the number entering $v$) are supplied. The endpoint functions $\out(v,j)$ and $\inn(v,j)$ return the $j$th outgoing and incoming neighbours, respectively, in arbitrary fixed orders. Each edge appears once in each relevant list. Coherent queries apply
\[
|v,j,z\rangle\longmapsto |v,j,z\mathbin\oplus\out(v,j)\rangle
\]
and the analogous incoming map. Here $z$ is the output register. The operation $\oplus$ is bitwise exclusive-or on binary endpoint encodings. Invalid positions return a fixed dummy value.

As in quantum graph algorithms with coherent working memory~\cite{adw}, we assume random access to current classical tables in superposition, at polylogarithmic logical cost per $O(\log(n+2))$-bit word. Tables are fixed during a quantum search and updated between searches. The bound includes list construction, updates, sorting, and logical output writes. It does not include physical loading of an oracle or the engineering cost of coherent memory. Without this memory assumption, the query bound alone is not a time bound.

For $K\subseteq V$, $G[K]$ is the induced graph: it has vertex set $K$ and exactly the edges of $G$ with both endpoints in $K$. A subproblem is stored as a list $K$ and a table mapping its vertex labels to local indices. A sorted table with binary search suffices for membership and index lookup in logarithmic time and $O(|K|)$ words. The oracle searches original adjacency positions and rejects endpoints outside $K$. This avoids scanning all edges to build a filtered list. Define
\begin{equation}
\label{eq:mass}
N_K=|K|,\qquad M_K^\pm=\sum_{v\in K}d_G^\pm(v),\qquad M_K=M_K^++M_K^-.
\end{equation}
These sums count adjacency entries whose other endpoint may be outside $K$. For disjoint sets $K$, $\sum_KN_K\le n$ and $\sum_KM_K\le2m$. We use these inequalities to bound the total search cost over disjoint recursive calls.

\subsection{Rooted structures}
\label{sec:structures}
Fix one original SCC $K_0$ and a root $r\in K_0$. All rooted structures below are for $G[K_0]$. A \emph{flow graph} is a directed graph with a root reaching every vertex. The reverse graph $G[K_0]^R$ reverses every edge and has the same root.

Let $T$ be a DFS tree rooted at $r$. Its \emph{preorder}, or discovery number, $\pi:K_0\to\{1,\ldots,|K_0|\}$ records the order in which DFS first visits the vertices. The inverse $\pi^{-1}$ maps a number back to its vertex. For a rooted tree $J$, let $E(J)$ be its tree edges. A vertex is an ancestor of $u$ if it lies on the root-to-$u$ tree path, and is a descendant of each of its ancestors. Write $J(u)$ for the set of descendants of $u$, including $u$. A proper ancestor differs from $u$. The depth of a vertex is its distance from the root in the tree. The lowest common ancestor $\LCA_J(x,y)$ is the deepest common ancestor of $x$ and $y$.

The dominator tree is denoted by $D$. A \emph{proper dominator} of $v$ is a dominator other than $v$ itself. The parent of a nonroot vertex $v$ is its \emph{immediate dominator} $\idom(v)$: the proper dominator of $v$ dominated by every other proper dominator~\cite{lt}. Following GIP~\cite[Section 2.1]{gip}, an edge is a \emph{bridge of the flow graph} if deleting it makes some vertex unreachable from $r$. We abbreviate this term to \emph{rooted bridge}.

For $v,u\in K_0$, write $v\leadsto u$ when a directed path from $v$ to $u$ exists. The classical \emph{loop set} of $u$ is
\begin{equation}
\label{eq:loop}
L_u=\text{the SCC containing $u$ in }G[T(u)]
=\{v\in T(u):v\leadsto u\text{ inside }G[T(u)]\}.
\end{equation}
The DFS-tree path from $u$ to each descendant supplies reachability in the other direction. The loop sets are \emph{laminar}: if two such sets intersect, one contains the other. In their \emph{loop-nesting tree} $H$, the parent $h(v)$ is the nearest proper ancestor $u$ of $v$ in $T$ with $v\in L_u$. The root has $h(r)$ null. The classical identity is $H(u)=L_u$~\cite{tarjan76,gip}. Thus $H$ describes inclusion among the labelled loop sets. Its parent edges need not be graph edges, and $H(u)$ need not be $T(u)$.

The symbols $T^R,\pi^R,D^R,H^R$ denote the separately computed DFS tree, its preorder, dominator tree, and loop-nesting tree in $G[K_0]^R$. In particular, $D^R$ and $H^R$ are not reversals of parent pointers. Edges selected in this orientation are reversed back before being added to the certificate.

\subsection{Prior algorithmic components}
\label{sec:interfaces}
An algorithm has \emph{bounded error} if its answer is correct with probability at least $2/3$ on every valid input. The following search primitives have bounded error. Given $q$ indexed candidates, quantum search finds a candidate satisfying a specified test, or reports that none exists, using $O(\sqrt q)$ test evaluations in expectation. With $t>0$ valid candidates the expected cost is $O(\sqrt{q/t})$ evaluations~\cite[Theorem 3 and the subsequent discussion]{bbht}. We verify each candidate returned by a search, so its only possible error is to miss all valid candidates. Quantum minimum finding returns an index attaining a minimum using $O(\sqrt q)$ value evaluations~\cite{minimum}. These evaluations must be reversible: they preserve the candidate index and shared data, write the answer by exclusive-or, and restore temporary registers to zero. Repetition reduces the error probability, adding logarithmic factors absorbed by $\Ot$. Empty candidate lists are handled directly. To obtain a DFS forest, start another DFS at an unvisited vertex whenever the current search finishes. Continue until all vertices have been visited.

\begin{proposition}[Quantum DFS and SCCs]
\label{prop:prior}
On $K$, using a membership test to reject neighbours outside $K$, a DFS forest and the SCC partition of $G[K]$ can be computed in expected $\Ot(N_K+\sqrt{N_KM_K})$ time, using quantum DFS~\cite[Section 3.2]{furrow} and the two-pass SCC algorithm of Sharir~\cite{sharir}.
\end{proposition}

Let $k_v$ count the DFS children of $v$. Each successful search from $v$ discovers one child. Exploring its subtree can only reduce the number of unvisited neighbours of $v$. As in Appendix~\ref{app:sweep}, the conditional expected search costs at $v$ therefore sum on each run to $\Ot(1+\sqrt{d_G^+(v)(k_v+1)})$. Cauchy--Schwarz, $\sum_v k_v\le N_K$ and iterated expectation give the forward bound. For SCCs, we use two quantum DFS passes in Sharir's algorithm~\cite{sharir}. The first records the order in which DFS finishes vertices. The second searches the reverse graph, starting vertices in decreasing finishing order.

\section{Dominator trees by read-only path minima}
\label{sec:dominators}
Consider $F=G[K]$ with a root $r$ reaching every vertex of $K$. Write $N=|K|$. Compute a DFS tree $T$ rooted at $r$ and its preorder $\pi:K\to\{1,\ldots,N\}$, with $\pi(r)=1$. In this section $\pi$ is the preorder for $F$, and $u\preceq_T v$ means that $u$ is an ancestor of $v$ in $T$, including $v$ itself.

\subsection{The classical identities and the candidates we search}
We first compute semidominators, auxiliary vertices from which the classical identities below recover immediate dominators. For $w\ne r$, the \emph{semidominator} $\sdom(w)$ is the vertex of smallest preorder admitting a positive-length path to $w$ whose internal vertices all have preorder greater than $\pi(w)$. Call any such path from $\sdom(w)$ a \emph{semidominator path} of $w$. Define the integer $s(w)=\pi(\sdom(w))$. Lengauer and Tarjan prove that $\sdom(w)$ is a proper ancestor of $w$~\cite[Lemma 3]{lt}.

Process vertices $w$ in decreasing preorder. At the stage for $w$, values $s(u)$ have already been computed exactly for vertices with $\pi(u)>\pi(w)$. For a predecessor $v$ of $w$, meaning a vertex with $(v,w)\in E(F)$, define
\begin{equation}
\label{eq:dom-candidate}
g_w(v)=
\begin{cases}
\pi(v),&\pi(v)<\pi(w),\\
\min\{s(u):u\preceq_T v,\ \pi(u)>\pi(w)\},&\pi(v)>\pi(w).
\end{cases}
\end{equation}
There is no edge $(w,w)$ in our graph model. The set in the second case contains $v$ and is therefore nonempty. We use the following classical identities without repeating their proofs.

\begin{proposition}[Lengauer--Tarjan identities~{\cite[Theorem 4 and Corollary 1]{lt}}]
\label{prop:ltidentities}
For every $w\ne r$,
\begin{equation}
\label{eq:dom-semi}
s(w)=\min_{(v,w)\in E(F)}g_w(v).
\end{equation}
After all $s$ values are known, let $z_w$ minimise $s(x)$ on the tree path $(\sdom(w),w]_T$, which excludes $\sdom(w)$ and includes $w$. Break ties by the smallest $\pi(x)$. Then
\begin{equation}
\label{eq:dom-recover}
\idom(w)=\begin{cases}
\sdom(w),&s(z_w)=s(w),\\
\idom(z_w),&s(z_w)<s(w).
\end{cases}
\end{equation}
\end{proposition}

Equation~\eqref{eq:dom-candidate} groups candidates by the last edge $(v,w)$ of a possible semidominator path. In its first case, the edge alone has no internal vertices. In its second case, a semidominator path to a minimising ancestor $u$, followed by the tree path from $u$ to $v$ and the edge $(v,w)$, has all internal preorders greater than $\pi(w)$. When this candidate attains the minimum in~\eqref{eq:dom-semi}, the concatenation is a semidominator path of $w$ (cycles, if any, can be removed). We call the selected incoming edge a \emph{last-edge witness} and retain it without expanding the path. This is the edge used by the classical preservation result in Proposition~\ref{prop:gip}(a).

\subsection{A path-query representation fixed during each search}
The classical \emph{link--eval} structure adds DFS-tree edges as vertices are processed and answers the path minima in~\eqref{eq:dom-candidate}. Its fast implementation uses \emph{path compression}: queries replace stored parent pointers by shortcuts and update stored minima, so later queries benefit from earlier ones~\cite[Sections 3--4]{lt}. A quantum minimum search must evaluate all predecessor candidates against the same memory contents. Undoing each path-compression update would discard the work that the classical running-time analysis reuses. We instead store the minima in a structure with a worst-case query bound that requires no shared updates during a query.

To express ancestor-path minima as array-interval queries, use the largest-child variant of the classical \emph{heavy-light decomposition}~\cite[Section 3]{sleator-tarjan}. At each internal vertex of $T$, choose a child whose descendant subtree is largest. Its edge is \emph{heavy}, and the other child edges are \emph{light}. The maximal paths of heavy edges partition the vertices. Store each heavy path, in order from its top vertex downwards, in consecutive positions of one array. For a vertex $u$, store its path's top vertex $\operatorname{head}(u)$, array position $\operatorname{pos}(u)$, and tree parent. A root-to-vertex path crosses at most $1+\lfloor\log_2 N\rfloor$ heavy paths: after a light edge, the subtree size is less than half its previous value.

At the beginning of the stage for $w$, the array entry for $u$ is
\[
\begin{cases}(s(u),\pi(u)),&\pi(u)>\pi(w),\\
(+\infty,\pi(u)),&\pi(u)\le\pi(w).
\end{cases}
\]
Pairs are compared \emph{lexicographically}: first compare their first coordinates, and use the second only to break a tie. We represent $+\infty$ by $N+1$, which exceeds every preorder number. A \emph{segment tree} is a balanced binary tree over the array positions, padded to a power of two. Each internal node stores the minimum pair below it. It answers a contiguous interval minimum by reading $O(\log(N+2))$ stored pairs. Changing one array entry updates the pairs on its path to the segment-tree root, also in $O(\log(N+2))$ time.

To query the ancestors of $v$, start with $x=v$. Query the interval from $\operatorname{pos}(\operatorname{head}(x))$ to $\operatorname{pos}(x)$. Then replace $x$ by the parent of $\operatorname{head}(x)$ and repeat. Stop after querying the heavy path that contains the root. These intervals cover the root-to-$v$ path. Among the array entries in these intervals, precisely those for ancestors $u$ with $\pi(u)>\pi(w)$ are finite. Thus the query returns the second case of~\eqref{eq:dom-candidate} and an attaining vertex. For example, if a root-to-$v$ path has preorders $1,2,3,4,5$ and the current vertex has preorder $3$, only entries $4$ and $5$ are finite. If their stored values are $1$ and $2$, the candidate value is $1$. The query returns their minimum without changing the stored array.

\begin{lemma}[Reversible path-minimum queries]
\label{lem:dom-readonly}
The representation takes $O(N)$ words and $O(N)$ preprocessing. A path query uses $O(\log^2(N+2))$ word operations in the worst case and can be evaluated reversibly without modifying the stored arrays. Each change of a single array entry (a point update), made between searches, takes $O(\log(N+2))$ word operations.
\end{lemma}
\begin{proof}
Subtree sizes, heavy paths, and array positions are found by two traversals of $T$. The segment tree has $O(N)$ nodes. Each of the $O(\log(N+2))$ path intervals requires $O(\log(N+2))$ node reads.

For a quantum evaluator, pad every query to the same worst-case number of operations (Appendix~\ref{app:probability}). Keep the intermediate addresses, comparisons, and answers in temporary registers. Copy the result to the output register by exclusive-or, then execute the operations backwards to restore all temporary registers to zero~\cite{bennett}. This uses $O(\log^2(N+2))$ temporary words. All shared arrays are read only throughout. Perform each point update classically after the quantum search ends. It changes only one root-to-leaf path in the segment tree.
\end{proof}

\subsection{Complete computation and cost}
For the incoming position $j$ of $w$ in the \emph{original} array, read $v=\inn(w,j)$. If $v\notin K$, return $+\infty$. Otherwise evaluate $g_w(v)$. Compare the pair $(g_w(v),j)$ so a tie chooses a fixed position. The data used by this evaluator are the input arrays, membership in $K$, the DFS tree and preorder, and the current segment tree. They remain fixed until the entire minimum search finishes. The simple branch $\pi(v)<\pi(w)$ and invalid positions use dummy rounds to match the path-query branch.

The algorithm performs the following steps.
\begin{enumerate}
\item Initialise the leaf for $u$ to $(+\infty,\pi(u))$ and unused leaves to $(+\infty,+\infty)$.
\item For $\pi(w)=N,N-1,\ldots,2$, use quantum minimum finding on the $d_G^-(w)$ original incoming positions. For the selected position with endpoint $v$, set $s(w)=g_w(v)$ and retain the edge $(v,w)$. Then insert $(s(w),\pi(w))$ at $\operatorname{pos}(w)$.
\item For each $w\ne r$, query the minimum pair on $(\pi^{-1}(s(w)),w]_T$ in the completed segment tree. Its second coordinate is $\pi(z_w)$. Apply $\pi^{-1}$ to obtain $z_w$. Process vertices in increasing preorder and apply~\eqref{eq:dom-recover}. Return the parent array $\idom$, the DFS edges, and all selected incoming edges.
\end{enumerate}
The queries in Step 3 use the same heavy-path intervals, stopping at $\sdom(w)$ and excluding its position. These deterministic queries use no original-graph accesses. The root has no immediate dominator, so record its parent as null. If $N=1$, return this one-vertex tree and no edges. Appendix~\ref{app:probability} gives the checks that bound work when a quantum search returns an incorrect answer.

\begin{theorem}[Dominator computation on original adjacency arrays]
\label{thm:dommasked}
On $G[K]$ with a root reaching every vertex of $K$, the algorithm computes the dominator tree and one last-edge witness for each nonroot vertex in expected $\Ot(N_K+\sqrt{N_KM_K})$ time using $O(N_K)$ working words. For any fixed $\alpha>0$, all answers are correct with probability at least $1-(n+2)^{-\alpha}$.
\end{theorem}
\begin{proof}
Condition on correct quantum searches and the DFS. At the stage for $w$, induction on decreasing preorder shows that the finite segment-tree values are precisely the correct $s(u)$ for $\pi(u)>\pi(w)$. Lemma~\ref{lem:dom-readonly} therefore evaluates~\eqref{eq:dom-candidate} correctly, and Proposition~\ref{prop:ltidentities} gives the correct $s(w)$. The parent edge of $w$ supplies a finite candidate, so every successful search returns an edge. The path argument following that proposition proves the witness property. The point update establishes the invariant for the next stage.

In Step 3, $w$ itself is on the queried path, so $s(z_w)\le s(w)$. If the inequality is strict, $z_w\ne w$ and is a proper ancestor of $w$. Thus $\pi(z_w)<\pi(w)$, and $\idom(z_w)$ is already known in increasing order. Equation~\eqref{eq:dom-recover} proves correctness of the returned dominator tree.

Choose each primitive's error probability at most $(n+2)^{-\alpha-c}$ for a sufficiently large fixed $c$ and use a union bound. Amplification and the path-query cost contribute only logarithmic factors. The minimum searches take
\[
\Ot\!\left(\sum_{w\in K\setminus\{r\}}\sqrt{d_G^-(w)}\right)
\subseteq \Ot\!\left(\sqrt{N_KM_K^-}\right).
\]
Preprocessing, point updates, and immediate-dominator recovery cost $O(N_K\log^2(N_K+2))$. Proposition~\ref{prop:prior} bounds the DFS cost. The arrays and trees use $O(N_K)$ words, and at most $2(N_K-1)$ edges are returned. Appendix~\ref{app:probability} bounds work also when a primitive fails.
\end{proof}

\begin{proposition}[Classical preservation results]
\label{prop:gip}
\begin{enumerate}[(a)]
\item The DFS tree and one last edge of a semidominator path for every nonroot vertex preserve the dominator tree~\cite[Section 6.2]{gt}.
\item A strongly connected spanning subgraph preserving the two DFS trees, the two dominator trees, the bridges of the two flow graphs, and the two loop-nesting trees preserves all partitions in~\eqref{eq:certificate}. This is the preservation implication of GIP's decompositions~\cite[Theorems 3.7 and 6.7, Section 9]{gip}.
\end{enumerate}
\end{proposition}

For Proposition~\ref{prop:gip}(a), the retained incoming edge still attains the minimum in~\eqref{eq:dom-semi} by induction in decreasing preorder. Appendix~\ref{app:dom-proof} gives the details.

For Proposition~\ref{prop:gip}(b), GIP describes failure components using dominator and loop subtrees. Preserving rooted bridges prevents sparsification from creating additional rooted bridges. Deleting the root $r$ leaves precisely the SCCs $H(x)$ for its children $x$ in $H$~\cite[Theorem 6.7 and the discussion before Corollary 6.8]{gip}.

Theorem~\ref{thm:domintro} follows by taking $K=V$ in Theorem~\ref{thm:dommasked} and applying Proposition~\ref{prop:gip}(a).

\section{LoopWitness: constructing and preserving loop sets}
\label{sec:loop}
Throughout this section $T$ and $\pi$ are fixed for one original SCC $K_0$. Each recursive call takes a stored list of vertices $K$. We prove that every call satisfies
\begin{equation}
\label{eq:invariant}
K=H(a)\quad\text{for some vertex }a.
\end{equation}
Initially $K=K_0=H(r)$. The algorithm is not given $H$. It finds smaller recursive sets by removing the vertices of the identified path in $H$ from $G[K]$ and computing the remaining SCCs. The original DFS preorder $\pi$ remains fixed throughout the recursion, even if an SCC subroutine performs its own traversal.

\subsection{A pivot reveals a path in the unknown tree}
For an integer threshold $b$, define
\[
F_b(K)=G[\{x\in K:\pi(x)\ge b\}].
\]
We first relate these threshold graphs to the loop sets. If a path starts at $u$ and all its vertices have preorder at least $\pi(u)$, all its vertices are descendants of $u$ in $T$: they were undiscovered when the search entered $u$, and DFS finishes all reachable such vertices before returning from $u$.

\begin{lemma}[Threshold components]
\label{lem:threshold}
Assume $K=H(a)$. For every $u\in K$, the SCC containing $u$ in $F_{\pi(u)}(K)$ is $H(u)$. More generally, every SCC of $F_b(K)$ is $H(w)$ for its minimum-preorder vertex $w$.
\end{lemma}
\begin{proof}
Let $X$ be an SCC of $F_b(K)$ and $w$ its minimum-preorder vertex. Paths inside $X$ and the DFS observation imply $X\subseteq T(w)$. Return paths to $w$ then give $X\subseteq L_w=H(w)$. Since $w\in H(a)$, the subtree $H(w)$ lies in $K$. All its vertices have preorder at least $\pi(w)\ge b$, and its induced graph is strongly connected. It is therefore contained in the same threshold SCC $X$. This proves equality. Taking $b=\pi(u)$ makes $u$ the minimum vertex of its SCC and proves the first assertion.
\end{proof}

Choose a pivot $p$ uniformly from the stored list $K$. A path survives in $F_b(K)$ exactly when its minimum vertex preorder is at least $b$. To find the highest reachability thresholds, we use the classical \emph{widest-path} model, which maximises a path's smallest capacity~\cite{pollack}. Assign vertex $x$ capacity $\pi(x)$. A path's capacity is the minimum of its vertex capacities, including both endpoints. The two directional labels are
\begin{align}
\label{eq:widest}
W_p^+(v)&=\max_{P:p\leadsto v\text{ in }G[K]}\ \min_{x\in P}\pi(x),&
W_p^-(v)&=\max_{P:v\leadsto p\text{ in }G[K]}\ \min_{x\in P}\pi(x).
\end{align}
The zero-length path at $p$ gives $W_p^+(p)=W_p^-(p)=\pi(p)$. Since $G[K]$ is strongly connected, both labels are defined for every $v\in K$.

An \emph{out-tree} rooted at $p$ has directed tree paths from $p$ to all vertices. An \emph{in-tree} has directed tree paths from all vertices to $p$. We call them \emph{widest-path witness trees} when these paths attain $W_p^+(v)$ and $W_p^-(v)$, respectively, for every $v\in K$.

As $b$ decreases, reachability from $p$ can only grow. We use the threshold at first discovery to determine each label and its witness edge.

\begin{lemma}[Widest paths with edge witnesses]
\label{lem:widest}
The two sweeps below compute the labels in~\eqref{eq:widest} and their witness trees with high probability. They take expected $\Ot(N_K+\sqrt{N_KM_K})$ time and $\Ot(N_K)$ working words.
\end{lemma}
For $W_p^+$, sweep through $K$ in decreasing order of $\pi$, activating one vertex at a time. Start with an empty queue and no active or marked vertices. To discover a vertex, mark it, assign it the current threshold, save its discovery edge unless it is $p$, and enqueue it.

When $x$ becomes active, set $b=\pi(x)$. If $x=p$, discover $p$ by the zero-length path. Otherwise search the original incoming array of $x$ for an edge from a marked vertex of $K$. If one is found, discover $x$ along that edge.

Before the next activation, process the queue until it is empty. For each vertex $u$ dequeued, repeatedly search its original outgoing array for an edge to an active, unmarked vertex of $K$. Discover the endpoint of each returned edge. Stop processing $u$ when the search reports none. The flags stay fixed during each search.

Assume the searches are correct. After we finish processing the queue at threshold $b\le\pi(p)$, the marked vertices are precisely those reachable from $p$ in $F_b(K)$. Thus first discovery gives $W_p^+$ and the discovery edges form the out-tree. Repeat on $G[K]^R$ with the same $\pi$ to obtain $W_p^-$ and reverse the tree edges to obtain the in-tree.

Each vertex enters the queue at most once. Appendix~\ref{app:sweep} proves correctness and bounds the search costs.

Mutual reachability requires both directions, so take the smaller threshold. Lemma~\ref{lem:path} shows that $\pi^{-1}$ maps this threshold to a common ancestor in $H$. Define
\begin{equation}
\label{eq:pivot}
c_p(v)=\min\{W_p^+(v),W_p^-(v)\},\qquad
P_p=\{\pi^{-1}(c_p(v)):v\in K\}.
\end{equation}

\begin{lemma}[The discovered path]
\label{lem:path}
For every $v\in K$,
\[
c_p(v)=\pi(\LCA_{H[K]}(p,v)),
\]
where $H[K]$ denotes the subtree of $H$ with vertex set $K$, rooted at $a$. Consequently $P_p$ is exactly the vertex set of the $a$-to-$p$ path in this unknown tree, including both endpoints.
\end{lemma}
\begin{proof}
The quantity $c_p(v)$ is the largest threshold at which $p$ and $v$ are present and mutually reachable. Let $u=\LCA_{H[K]}(p,v)$. They lie in the threshold SCC $H(u)$ at threshold $\pi(u)$, so $c_p(v)\ge\pi(u)$. At any higher threshold, a component containing both would, by Lemma~\ref{lem:threshold}, be some $H(w)$ with $\pi(w)>\pi(u)$. Such $w$ would be a common ancestor below $u$, a contradiction. Every resulting lowest common ancestor lies on the $a$-to-$p$ path. Conversely each vertex $u$ on that path occurs by setting $v=u$.
\end{proof}

\subsection{Residual subtrees and retained witnesses}
\begin{lemma}[Residual SCCs are entire loop subtrees]
\label{lem:residual}
Every SCC $X$ of $G[K\setminus P_p]$ equals $H(b)$, where $b$ is its minimum-preorder vertex. These sets are exactly the subtrees attached to the removed path in $H[K]$.
\end{lemma}
\begin{proof}
All vertices of $X$ are reachable from $b$ along paths inside $X$ whose vertices have preorder at least $\pi(b)$. The DFS observation gives $X\subseteq T(b)$, and return paths to $b$ give $X\subseteq H(b)$.

For the reverse inclusion, $H(b)\subseteq K$ because $K$ is an entire subtree and contains $b$. No vertex of $H(b)$ is on $P_p$: if a root-to-pivot path contained a descendant of $b$, it would also contain $b$, whereas $b$ survives. Thus $G[H(b)]$ remains strongly connected after removal of $P_p$. Maximality of $X$ gives $H(b)\subseteq X$. These SCCs partition $K\setminus P_p$ into full $H$-subtrees. The parent of each subtree root lies on $P_p$. Otherwise the parent also survives. Its loop set avoids $P_p$ by the same root-to-pivot path argument. That loop set is strongly connected and contains both the parent and $b$. The parent would therefore lie in $X$, although its preorder is smaller than $\pi(b)$. This contradicts the choice of $b$.
\end{proof}

Recursion connects each residual SCC internally. To connect the parts of each loop set along the path, make each vertex of $P_p$ a singleton \emph{block} and each residual SCC a block. Use the discovery order of each sweep to traverse its witness tree from $p$. In both trees, parents precede their children. In the in-tree this traversal goes against the edge directions. In each traversal, for every block other than $\{p\}$, keep the edge between the first vertex visited in that block and its parent, in its original direction in $G[K]$.

\begin{lemma}[One pair of trees witnesses the whole path]
\label{lem:witness}
For every $u\in P_p$, the selected edges inside $H(u)$ make its blocks strongly connected after each block is contracted to one vertex.
\end{lemma}
\begin{proof}
Fix $u\in P_p$. Each residual SCC is a subtree of $H$ disjoint from the path, so it lies wholly inside or wholly outside $H(u)$. Thus $H(u)$ is a union of whole blocks and includes $\{p\}$. For $x\in H(u)$, both labels of $x$ are at least $\pi(u)$. The tree paths $p\leadsto x$ and $x\leadsto p$ lie in $F_{\pi(u)}(K)$. Their concatenation makes every vertex on either path mutually reachable with $p$ in that graph. Hence both paths lie entirely in its SCC $H(u)$ by Lemma~\ref{lem:threshold}.

In either traversal, the parent of the first vertex visited in a nonpivot block belongs to a block visited earlier. If the block lies in $H(u)$, the parent does too, by the path argument. Following the parent links between blocks strictly decreases first-visit times and therefore leads to $\{p\}$ without leaving $H(u)$. The out-tree supplies paths from $\{p\}$ to every block and the in-tree supplies paths back.
\end{proof}

\begin{algorithm}[ht]
\caption{\LoopWitness$(K)$, with fixed original preorder $\pi$.}
\label{alg:loop}
The global edge set $Q$ is initially empty. The parent array $h$ is initially unset except that $h(r)$ is null.
\begin{enumerate}
\item If $|K|=1$, return. Its root's parent is already set by the caller, unless it is $r$.
\item Choose $p$ uniformly from the explicit vertex list $K$. Compute $W_p^+,W_p^-$ and their two witness trees on $G[K]$.
\item Form $c_p$ and $P_p$ by~\eqref{eq:pivot}. Sort $P_p=(u_0,\ldots,u_t)$ by increasing $\pi$. For $i=1,\ldots,t$, set $h(u_i)=u_{i-1}$. Leave $h(u_0)$ unchanged.
\item Compute the SCC lists $X$ of $G[K\setminus P_p]$. For each list, find $b=\arg\min_{x\in X}\pi(x)$ and set $h(b)=\pi^{-1}(c_p(b))$ using the current call's labels.
\item Form the blocks and add the edges selected by the two traversals of Lemma~\ref{lem:witness} to $Q$.
\item Release the trees and label arrays. Call \LoopWitness$(X)$ for each list $X$, processing the lists sequentially.
\end{enumerate}
\end{algorithm}

\subsection{The full recursion and explicit parent reconstruction}
Algorithm~\ref{alg:loop} reconstructs $H$. Lemmas~\ref{lem:path} and~\ref{lem:residual} show that its recursive lists satisfy~\eqref{eq:invariant}. Along the removed path, increasing preorder is the ancestor order, so consecutive vertices are parent and child. A residual subtree $X=H(b)$ attaches to the path at $\LCA_H(p,b)$. Equation~\eqref{eq:pivot} therefore gives the parent of $b$. Recursive calls fill the remaining internal pointers and never overwrite the already assigned parent of their root.

The formula $h(b)=\pi^{-1}(c_p(b))$ is used only for residual roots. Applying it to all vertices would be wrong: for a vertex $v$ on the pivot path it returns $v$ itself. The parent array describes edges of the loop-nesting tree, whereas $Q$ contains original graph edges.

\begin{theorem}[Correctness of loop construction]
\label{thm:loopcorrect}
If every quantum subroutine returns its correct answer, Algorithm~\ref{alg:loop}, run without a recursion-depth limit, computes the loop-nesting tree $H$ and a set $Q$ of at most $2(|K_0|-1)$ edges such that $S_T=(K_0,E(T)\cup Q)$ has the same loop sets and the same $H$ as $G[K_0]$.
\end{theorem}
\begin{proof}
Each nontrivial call removes a nonempty path containing its pivot. The residual-subtree invariant and the preceding parent argument prove the correctness of every assigned pointer.

We prove by induction on $|K|$ that the edges selected in the call and its descendants make every $H(u)$ with $u\in K$ strongly connected. A singleton needs no edges. By induction each residual block is strongly connected, and every loop set contained in it is preserved. For $u\in P_p$, Lemma~\ref{lem:witness} connects the blocks of $H(u)$ in both directions. Join consecutive selected edges by paths inside their common block. This gives strong connectivity within $H(u)$.

Let $\mathcal X$ be the family of residual SCCs and $q=|P_p|+|\mathcal X|$ the number of blocks. Each tree contributes at most $q-1$ edges. By the same induction the total is at most
\[
  2(q-1)+\sum_{X\in\mathcal X}2(|X|-1)=2(|K|-1).
\]

Every threshold SCC on $K_0$ is a loop set by Lemma~\ref{lem:threshold}. Hence $Q$ alone preserves every threshold SCC partition, since deleting edges cannot merge SCCs. In $S_T$, the DFS tree $T$ and preorder $\pi$ remain valid under the neighbour order realised by the original DFS, restricted to retained edges. Each $H(u)$ stays strongly connected inside $T(u)$ and cannot grow by edge deletion. These unchanged loop sets determine $H$.
\end{proof}

\subsection{Depth, time, and storage}
\label{sec:loopcost}
Correctness holds for every choice of pivots. Choosing each pivot uniformly controls the recursion depth.

Each nontrivial call uses two sweeps, one residual SCC computation, and list operations. Apart from sorting the pivot path, its expected local cost is $\Ot(N_K+\sqrt{N_KM_K})$. Distinct pivot paths are disjoint, so sorting them costs $O(n\log(n+2))$ in total. Initialise a shared array of local indices once for $V$. Each call sets and clears only the entries for $K$. With this array and the two discovery orders, forming $P_p$, assigning block indices and traversing the trees take $O(N_K)$ time.

\begin{lemma}[Balanced removal with constant probability]
\label{lem:balance}
In a call on $K=H(a)$ with $N=|K|>1$, the probability that every recursive child has at most $N/2$ vertices is greater than $1/2$.
\end{lemma}
\begin{proof}
Let $z$ be the deepest vertex of $H[K]$ whose subtree has more than $N/2$ vertices. These large subtrees form a chain, and every child subtree of $z$ has size at most $N/2$. With probability $|H(z)|/N>1/2$, the pivot lies in $H(z)$, so the removed path contains $z$. A residual subtree branching above $z$ is disjoint from $H(z)$ and has fewer than $N/2$ vertices. One branching at or below $z$ lies in a child subtree of $z$ and has at most $N/2$ vertices.
\end{proof}

First consider the ideal execution in which every primitive is correct. For each vertex in a nontrivial call on $K$, the call removes it or leaves it in a child of size at most $|K|/2$ with conditional probability at least $1/2$. A binomial tail bound and a union bound give depth $O(\log(n+2))$ with high probability. Appendix~\ref{app:probability} gives the calculation and accounts for primitive errors.

The implemented algorithm aborts if recursion exceeds a suitable multiple of $\log(n+2)$. At any one depth, the recursive sets are disjoint. By~\eqref{eq:mass} and Cauchy--Schwarz,
\begin{equation}
\label{eq:depthcost}
\sum_K\bigl(N_K+\sqrt{N_KM_K}\bigr)
\le n+\sqrt{\Bigl(\sum_KN_K\Bigr)\Bigl(\sum_KM_K\Bigr)}
\le n+\sqrt{2nm}.
\end{equation}
The depth cap therefore gives expected $\Ot(n+\sqrt{nm})$ time. This accounting remains valid when a recursive set has few internal edges but large original degrees.

The progress checks in Appendix~\ref{app:probability} preserve disjoint recursive lists even after an erroneous primitive. Thus~\eqref{eq:depthcost} bounds the overall expected work, including runs with errors. Amplification and the depth analysis give the stated success probability. Process children sequentially and release the witness trees and labels after recording child attachments. Pending lists are disjoint, so total storage, including retained edges, is $\Ot(n)$ words.

\begin{corollary}[LoopWitness complexity]
\label{cor:loop}
Across the original SCCs, \LoopWitness{} constructs their loop-nesting trees and at most $2(n-\kappa(G))$ loop-witness edges in expected $\Ot(n+\sqrt{nm})$ time, with high probability of simultaneous correctness. Repeating on the reverse graph with its independently computed preorder $\pi^R$ gives the same guarantee for $H^R$.
\end{corollary}

\section{From loop witnesses to exact single-failure sparsification}
\label{sec:assembly}
\subsection{Dominator and bridge witnesses}
For each rooted original SCC $K_0$, keep its DFS tree and the selected incoming edges from Theorem~\ref{thm:dommasked}. These at most $2(|K_0|-1)$ edges preserve $D$ by Proposition~\ref{prop:gip}(a). Minimum finding already returns these witnesses.

Dominator preservation alone need not prevent a new rooted bridge. For each $v\ne r$, define
\begin{equation}
\label{eq:outside}
A_v=\{(x,v)\in E(G[K_0]):x\notin D(v)\}.
\end{equation}
The classical criterion states that an edge entering $v$ is a rooted bridge exactly when it is the unique member of $A_v$~\cite[Algorithm 1, Case 3]{gt}. Appendix~\ref{app:bridge-criterion} recalls why this criterion holds.

Use two quantum searches of $v$'s original incoming positions to retain up to two distinct edges of $A_v$. Accept an endpoint $x$ only if $x\in K_0\setminus D(v)$, and exclude the first returned edge from the second search. A linear-time traversal of $D$ supports constant-time membership tests (Appendix~\ref{app:bridge-criterion}). These searches cost
\[
\Ot\!\left(\sum_{v\in K_0}\bigl(1+\sqrt{d_G^-(v)}\bigr)\right)
\subseteq\Ot(N_{K_0}+\sqrt{N_{K_0}M_{K_0}^-}).
\]
If $A_v$ was a singleton, its unique edge remains. If it had at least two members, the retained graph still contains at least two edges of $A_v$. Since $D$ is already preserved, the same criterion applies in the subgraph, which therefore has exactly the original rooted bridges.

\subsection{Assembling the certificate}
\begin{enumerate}
\item Compute the SCCs (Proposition~\ref{prop:prior}). Keep all vertex labels. Process each nonsingleton SCC $K_0$ separately, with an arbitrary root $r$.
\item In $G[K_0]$, compute $T,\pi,D$, save the dominator witnesses, and add the bridge witnesses of~\eqref{eq:outside}. Run \LoopWitness{} and retain its selected edges $Q$.
\item Repeat Step 2 in $G[K_0]^R$ with preorder $\pi^R$. Reverse the selected edges back.
\item Sort and deduplicate the retained ordered endpoint pairs. Return their union over all components and both orientations, with vertex set $V$, as the certificate $C$.
\end{enumerate}

Both sweeps use $\pi$ in Step 2, even for $W_p^-$ on $G[K]^R$. Both use $\pi^R$ in Step 3.

\begin{proof}[Proof of Theorem~\ref{thm:main}]
Assume first that the quantum primitives are correct and the depth cap is respected. On each original SCC, the two orientations preserve their DFS trees, dominators, rooted bridges, and loop sets. Taking the union of the selected edges preserves these properties: adding original edges cannot destroy the retained paths, and cannot introduce paths absent from the original graph. The retained DFS trees supply paths from $r$ to every vertex and back to $r$. Thus $C$ is strongly connected on the component. Proposition~\ref{prop:gip}(b) shows that $C$ preserves the SCC partition after every single failure there, including deletion of $r$.

A path cannot leave an original SCC and return, since every intermediate vertex would belong to that SCC. Deletion cannot merge original SCCs. Thus we combine the component certificates and omit cross-component edges without enumerating them. A failure outside a component leaves its partition unchanged.

An omitted internal edge is a rooted bridge in neither orientation. Its deletion preserves reachability to and from $r$ in $G$ and leaves $C$ unchanged.

In either orientation of $K_0$, the dominator witnesses (including the DFS tree), bridge witnesses and loop witnesses each contribute at most $2(|K_0|-1)$ edges. Hence
\[
  |E(C)|\le 12\sum_{K_0}(|K_0|-1)=12(n-\kappa(G))\le 12n.
\]
By~\eqref{eq:mass} and Cauchy--Schwarz, the nonrecursive stages take expected $\Ot(n+\sqrt{nm})$ time. Corollary~\ref{cor:loop} bounds the loop stages by the same quantity. Sorting and deduplicating costs $\Ot(n)$. The working storage is $\Ot(n)$ words, including witnesses. Appendix~\ref{app:probability} gives the success probability and accounts for work even when a primitive fails.
\end{proof}

\subsection{Sensitivity consequences and output costs}
Once $C$ is explicit, GIP's sensitivity preprocessing costs $O(n)$~\cite{gip}, giving total expected preprocessing time $\Ot(n+\sqrt{nm})$. A vertex failure, or an edge failure identified by its index in $C$'s edge list, can be queried for the SCC count, smallest or largest component size, or whether two surviving vertices share an SCC, in $O(1)$ time. Reporting the full partition costs $O(n)$. Thus the count and two extreme sizes for each of the $n$ vertex failures take $O(n)$ additional time.

For an original edge named by its endpoints, binary search in sorted $E(C)$ adds $O(\log(n+2))$ lookup time. An absent edge uses the no-failure answer. Appendix~\ref{app:queries} explains how to combine original components. Writing an answer for each of the $m$ edge failures requires $\Omega(m)$ output operations. Reporting an SCC label for every surviving vertex after each of the $n$ vertex failures can require $\Omega(n^2)$ output operations. This representation does not support arbitrary one-way reachability or multiple failures.

\section{Matching query lower bounds on graph families}
\label{sec:lower}
\begin{theorem}[Hard families with input-independent degrees]
\label{thm:lower}
For every pair of integers $1\le d\le k$, there is a family of strongly connected simple digraphs with
\begin{equation}
\label{eq:parameters}
n=2+2d+2k,\qquad m=2kd+6d+5k+2,
\end{equation}
and a designated vertex $r$, for which computing $\kappa(G-r)$ with bounded error requires $\Omega(k\sqrt d)=\Omega(\sqrt{nm})$ quantum adjacency-array queries. The bound holds with both incoming and outgoing arrays and input-independent degrees. It also holds for constructing a certificate satisfying~\eqref{eq:certificate}.
\end{theorem}

\subsection{The Boolean problem and its adversary bound}
The hidden input is a $k$-by-$d$ array $x=(x_{ij})$ of bits, with at most one $1$ in each row. A \emph{bit} is an entry $x_{ij}\in\{0,1\}$, queried by its two indices. A \emph{row} is the $d$ entries with a fixed first index $i$. We will make the SCC count reveal the number of zero rows and hence the parity defined below:
\[
y_i=\bigvee_{j=1}^d x_{ij},\qquad f(x)=\bigoplus_{i=1}^k y_i.
\]
The OR operation $\bigvee$ is $1$ exactly when some bit is $1$. The parity operation $\bigoplus$ is the sum modulo $2$. If $z_0$ is the number of zero rows, then $f(x)=(k-z_0)\bmod2$.

Let $Q(f)$ denote the minimum worst-case number of quantum bit queries needed to compute $f$ with bounded error. The spectral adversary method gives the following bound~\cite{bss,hls}.
\begin{lemma}[Parity of promised row ORs]
\label{lem:rowlower}
For the promised $k$-by-$d$ inputs above, $Q(f)=\Omega(k\sqrt d)$.
\end{lemma}
Appendix~\ref{app:adversary} gives the adversary matrix and its norm calculation. We now encode these inputs as graphs with input-independent degrees.

\subsection{A switched-edge graph reveals the parity}
Use distinct vertices
\[
\{r,t\}\ \cup\ \{a_j,z_j:1\le j\le d\}\ \cup\ \{b_i,c_i:1\le i\le k\}.
\]
Write $u\to v$ for edge $(u,v)$ and $u\leftrightarrow v$ for both directed edges. Add fixed edges $t\leftrightarrow a_j$ and $b_i\to t$, and for each pair $(i,j)$ add the two edges below. Switching this pair preserves all incoming and outgoing degrees:
\begin{equation}
\label{eq:switch}
\begin{array}{c|cc}
x_{ij}&\text{first edge}&\text{second edge}\\\hline
1&a_j\to b_i&z_j\to c_i\\
0&a_j\to c_i&z_j\to b_i
\end{array}
\end{equation}
Finally add $r\leftrightarrow v$ for every other vertex $v$. The graph is simple and strongly connected through $r$. There are $2kd$ switched edges, $2d+k$ other fixed edges, and $2(n-1)$ edges incident to $r$. Together with the vertex count, this gives~\eqref{eq:parameters}, independently of $x$.

After deleting $r$, the vertices $t$ and all $a_j$ lie in one SCC. A row $i$ containing a $1$ gives an edge $a_j\to b_i$, and $b_i\to t$ places $b_i$ in that SCC. For a zero row $i$, every incoming edge to $b_i$ comes from some $z_j$. Each $z_j$ has indegree zero after deletion, so the SCC containing $t$ cannot reach any $z_j$ or $b_i$. The vertex $b_i$ is therefore a separate singleton. Every $z_j$ is itself a singleton, as is every $c_i$, which has outdegree zero. Consequently
\begin{equation}
\label{eq:count}
\kappa(G-r)=1+d+k+z_0.
\end{equation}
This one count determines $z_0$ and hence the parity $f(x)$.

\subsection{Coherent simulation with fixed array lengths}
The switches preserve all incoming and outgoing degrees. Each adjacency entry can be assigned a fixed position whose endpoint depends on at most one input bit. Appendix~\ref{app:array-slots} gives these positions and shows that each coherent adjacency query uses at most two bit queries.

\begin{proof}[Proof of Theorem~\ref{thm:lower}]
A graph algorithm for the designated count would, by the simulation and~\eqref{eq:count}, compute $f$ with at most twice as many bit queries. The adversary bound implies $\Omega(k\sqrt d)$ graph queries. If the algorithm instead outputs an explicit certificate, compute $\kappa(C-r)$ classically on that output with no further original-graph queries. Its guarantee yields the same reduction.

For $1\le d\le k$, the parameters satisfy $n=\Theta(k)$ and $m=\Theta(kd)$. Thus $k\sqrt d=\Theta(\sqrt{nm})$ and $n+\sqrt{nm}=\Theta(\sqrt{nm})$. Appendix~\ref{app:adversary} extends the bound to worst-case expected query cost.
\end{proof}

\begin{corollary}[Dominators and randomised classical queries]
\label{cor:bounds}
On the families of Theorem~\ref{thm:lower}, computing the dominator tree rooted at $t$ requires $\Omega(\sqrt{nm})$ quantum queries. Computing $\kappa(G-r)$ or constructing an exact single-failure SCC certificate requires $\Omega(m)$ randomised classical queries. Both bounds hold for bounded error and worst-case expected query cost.
\end{corollary}
With root $t$, the parent of $b_i$ is $r$ if row $i$ is zero and $t$ otherwise. The classical bound holds even for arrays with at most one nonzero entry. See Appendix~\ref{app:other-bounds} for both proofs.

\begin{samepage}
\section{Research methodology and AI assistance}
Generative AI tools (ChatGPT and Codex) were used during the development of this work to explore and refine some research ideas, suggest possible proof approaches, identify potential corner cases, draft small finite-instance checking scripts, reorganise parts of the manuscript, and assist with language and \LaTeX{} editing. In particular, AI tools were used to explore aspects of the read-only dominator evaluator, the LoopWitness recursion and its preservation arguments. We also used these tools to examine the reviewers' suggestions, draft our response, and help revise the manuscript.

\smallskip\noindent\textbf{Acknowledgements.} We thank the anonymous reviewers for their helpful comments.
\label{main-end}
\end{samepage}
\backmatterbreak

\backmatterbreak
\appendix

\section{Correctness and cost of the decreasing-preorder sweep}
\label{app:sweep}
\begin{proof}[Proof of Lemma~\ref{lem:widest}]
Assume the searches are correct. Before $p$ becomes active, no vertex is marked. Once $p$ is active, we show that after all queued vertices have been processed at threshold $b$, the marked vertices are exactly those reachable from $p$ in $F_b(K)$. The discovery edges give paths to all marked vertices. Conversely, suppose a path in $F_b(K)$ from $p$ reaches an unmarked vertex. Let $v$ be the first such vertex on the path and $u$ its predecessor. If $v$ was active when $u$ was processed, the outgoing searches from $u$ could not have finished with $v$ unmarked. Otherwise the incoming search at activation of $v$ would have found a marked predecessor.

Every path capacity equals $\pi(x)$ for some $x\in K$. Hence the threshold at first discovery of $v$ is $W_p^+(v)$. Each parent was marked before its child, so the edges form an out-tree. Its path to $v$ uses only vertices active when $v$ was discovered and hence attains $W_p^+(v)$. Repeat on $G[K]^R$ with the same $\pi$ to obtain $W_p^-$. Reversing the second out-tree gives the in-tree of $G[K]$.

For the cost analysis, we verify each returned edge and allow searches to miss eligible positions. Sorting $K$ costs $\Ot(N_K)$ time. By Cauchy--Schwarz, one incoming search per nonpivot vertex costs $\Ot(N_K+\sqrt{N_KM_K^-})$ in expectation.

For the outgoing searches from $u$, let $d=d_G^+(u)$ and let $k_u$ be the number of vertices they discover. With $t$ eligible positions, the conditional expected cost of a search given the history so far is $\Ot(1+\sqrt{d/\max\{1,t\}})$ by Section~\ref{sec:interfaces}. On any run, if $j$ discoveries remain at $u$, including the current one, then $t\ge j$. Indeed, no new vertex becomes active while we process $u$, and marking only removes eligible positions. Including the final search, the conditional bounds therefore sum on that run to
\[
  \Ot\!\left(1+\sqrt d+\sum_{j=1}^{k_u}\sqrt{d/j}\right)
  =\Ot\!\left(1+\sqrt{d(k_u+1)}\right).
\]
Since $\sum_u k_u\le N_K-1$, Cauchy--Schwarz and iterated expectation give $\Ot(N_K+\sqrt{N_KM_K^+})$ expected time for the outgoing searches. Each vertex enters the queue at most once. The queue, flags, labels and tree use $O(N_K)$ words. The reverse sweep interchanges the two degree sums. Both sweeps use $O(N_K)$ searches, so logarithmic amplification gives high probability of simultaneous correctness as in Appendix~\ref{app:probability}.
\end{proof}

\section{Probability bounds and bookkeeping}
\label{app:probability}
Fix $\alpha>0$. First analyse the ideal process in which every quantum primitive is correct. Fix a vertex in a nontrivial call. By Lemma~\ref{lem:balance}, the call removes it or reduces the size of its recursive set by at least half with conditional probability at least $1/2$. Call either outcome progress for this analysis. Represent an event of progress with conditional probability $\rho\ge1/2$ by $U\le\rho$, where $U$ is a fresh uniform random number in $[0,1]$. Then $U\le1/2$ suffices for progress, and these sufficient events are independent fair coin tosses. Once the vertex is removed or its list is a singleton, continue the tosses and count every subsequent trial as progress for this analysis alone. After $\lceil\log_2(n+2)\rceil$ events of progress, the vertex has been removed or its recursive set is a singleton.

Let $Z$ count heads in $t$ independent fair coin tosses. Markov's inequality gives
\[
\Pr[Z\le t/4]\le 3^{t/4}\mathbb E[3^{-Z}]
=\bigl(3^{1/4}\cdot2/3\bigr)^t<e^{-t/8}.
\]
Count the initial call as depth zero. Choose the integer depth cap $L=\lceil c_\alpha\log(n+2)\rceil$ large enough that $L/4\ge\lceil\log_2(n+2)\rceil$ and a union bound over vertices and both orientations is at most $\tfrac12(n+2)^{-\alpha}$. Abort if recursion depth exceeds $L$.

Give each primitive, conditional on the previous execution, failure probability at most $(n+2)^{-\alpha-10}/c$ for a sufficiently large constant $c$. Each sweep makes at most $N_K$ incoming searches, $N_K-1$ successful outgoing searches and $N_K$ final outgoing searches. DFS and the dominator and bridge computations also use at most a linear number of primitive calls per list. Disjointness at each depth and the depth cap give $O(n(L+1))$ calls in total. Logarithmic amplification and an adaptive union bound give probability at most $\tfrac12(n+2)^{-\alpha}$ of any primitive error.

Couple the implementation to the ideal execution by using the same pivots and primitive outcomes while their histories agree. In the ideal execution, impose no depth cap and replace each incorrect primitive answer by a correct one. The executions agree throughout unless a primitive fails in the implementation or the ideal recursion exceeds depth $L$. The two probability bounds therefore give a total failure probability of at most $(n+2)^{-\alpha}$ without conditioning the pivot choices on future search outcomes.

The following checks bound work even when a primitive gives a wrong answer. Validate each returned edge against its search predicate. Visit a vertex at most once per DFS and enqueue it at most once per sweep. Check that each rooted DFS and each sweep covers its input list, that witness parents precede their children in discovery order, and that all reported parents and labels have valid indices. Require $p\in P_p\subseteq K$ and check that the residual lists partition $K\setminus P_p$. Stop if any check fails. The cost bound in Appendix~\ref{app:sweep} uses only verified discoveries and monotone marking, so it remains valid after a missed discovery. The lists at each depth remain disjoint, and the edge count in Theorem~\ref{thm:loopcorrect} still applies. Equation~\eqref{eq:depthcost} thus bounds the overall expected work.

In Step 2 of the dominator algorithm, check that the returned edge is valid and that $s(w)\in\{1,\ldots,N\}$. Then check that $\pi^{-1}(s(w))$ is a proper ancestor of $w$. Stop if any check fails. Test ancestry using $w\in T(u)$ if and only if $\pi(u)\le\pi(w)<\pi(u)+|T(u)|$, with $u\ne w$ for proper ancestry. All later path queries have fixed loop bounds and valid endpoints, even if an earlier answer was wrong. Thus such errors do not increase their cost.

Initialise the original degree and preorder tables once. Set and clear flags only for vertices of the current list. Process recursive children one at a time. The disjoint pending lists and the current list use $O(n)$ words. Record child attachments and select the edges before releasing the current witness trees and labels. Store the $O(n)$ retained ordered endpoint pairs from both orientations in a list, then sort and remove duplicates. Allowing polylogarithmic temporary working memory, $O(n\log^2(n+2))$ words suffice. Empty graphs and singleton original components are handled directly.

\paragraph*{Fixed-round path queries.}
For the quantum evaluator in Lemma~\ref{lem:dom-readonly}, give every candidate the same number of rounds: $1+\lceil\log_2 N\rceil$ path rounds and $1+\lceil\log_2 N\rceil$ segment-tree rounds per interval. In the standard iterative interval query, each segment-tree round reads at most two nodes and moves both interval boundaries up one level. After a query has finished, controlled operations read a fixed dummy entry and leave its answer unchanged.

\section{Adjacency-matrix variant}
\label{app:matrix}
If the input instead supplies a coherent adjacency-bit oracle for every ordered vertex pair, use $n$ candidate positions per vertex and mark missing edges invalid. Incoming queries exchange the two endpoint indices. At one recursion depth, the sum of local search terms is at most
\[
\sum_K\sqrt{N_K\cdot 2nN_K}=\sqrt{2n}\sum_KN_K\le\sqrt2\,n^{3/2}.
\]
The same method therefore takes expected $\Ot(n^{3/2})$ time with coherent working-memory access and outputs an $O(n)$-edge certificate. For the lower-bound graph, every variable matrix entry is one bit $x_{ij}$ or its complement. All other entries are fixed. Its coherent simulation also costs a constant number of bit queries. Taking $d=k$ in Theorem~\ref{thm:lower} proves $\Omega(n^{3/2})$ matrix queries. This variant queries the matrix directly. It does not first build adjacency arrays.

\section{Details of the query lower bounds}
\label{app:adversary}
We prove Lemma~\ref{lem:rowlower} for the row ORs and parity function defined in Section~\ref{sec:lower}.

We use the spectral adversary theorem of Barnum, Saks, and Szegedy~\cite{bss}, in the form stated by H\o yer, Lee, and \v{S}palek~\cite[Theorem 1]{hls}. Let $\Gamma$ be a nonzero real symmetric nonnegative matrix indexed by valid inputs, with $\Gamma_{xy}=0$ whenever $f(x)=f(y)$. Let $(\Delta_{ij})_{xy}=1$ when inputs $x,y$ differ at bit $(i,j)$, and zero otherwise. Then bounded-error quantum query complexity satisfies
\begin{equation}
\label{eq:adversary}
Q(f)=\Omega\!\left(\frac{\norm{\Gamma}}{\max_{i,j}\norm{\Gamma\circ\Delta_{ij}}}\right).
\end{equation}
Here $\norm{\cdot}$ denotes operator norm (the largest singular value), and $\circ$ is entrywise matrix product.

Encode promised row $i$ by $q_i\in\{0,1,\ldots,d\}$: zero means an all-zero row, and $j$ means that column $j$ is its sole $1$. Write $q=(q_1,\ldots,q_k)$ for the full input encoding. Let $A$ be the $(d+1)$-dimensional star matrix, with $A_{0j}=A_{j0}=1$ for $1\le j\le d$ and all other entries zero. It has norm $\sqrt d$ and a unit eigenvector $u$ with
\[
u_0=1/\sqrt2,\qquad u_j=1/\sqrt{2d}\quad(1\le j\le d)
\]
for eigenvalue $\sqrt d$. For $i\in\{1,\ldots,k\}$, define a matrix $\Gamma_i$ on the full input encodings by $(\Gamma_i)_{q,q'}=A_{q_i,q'_i}$ if $q_\ell=q'_\ell$ for every $\ell\ne i$, and zero otherwise. Set $\Gamma=\sum_i\Gamma_i$. Two inputs indexing a nonzero entry of $\Gamma$ differ in exactly one row: one has a zero row and the other has a single $1$ in that row. They therefore have opposite parity. The matrix $\Gamma$ is also real, symmetric, and nonnegative, so it satisfies the hypotheses of the adversary theorem. Each $\Gamma_i$ acts as a copy of $A$ for each fixed assignment of the other rows, so its norm is $\sqrt d$. The triangle inequality gives $\norm{\Gamma}\le k\sqrt d$. The unit vector with entry $\prod_i u_{q_i}$ at encoding $q$ is an eigenvector of every $\Gamma_i$ for $\sqrt d$, giving equality.

For a query to $(i,j)$, all summands but the $i$th vanish in $\Gamma\circ\Delta_{ij}$ because they leave row $i$ unchanged. In the remaining summand only $0\leftrightarrow j$ survives from each copy of the star. The resulting matrix has norm $1$. Equation~\eqref{eq:adversary} therefore yields $Q(f)=\Omega(k\sqrt d)$.

The bound also applies to worst-case expected query cost. Amplify the resulting Boolean algorithm by a constant number of repetitions. Then truncate after a large constant multiple of its worst-case expected cost. Markov's inequality bounds the extra abort probability by a small constant. This gives a bounded-query algorithm, to which the adversary lower bound applies.

The certificate reduction uses a vertex failure and gives no lower bound for an edge-only certificate.

\subsection{Dominator and classical query lower bounds}
\label{app:other-bounds}
\begin{proof}[Proof of Corollary~\ref{cor:bounds}]
If row $i$ is zero, then in $G-r$ every edge into $b_i$ comes from a vertex $z_j$ of indegree zero. Thus every path from $t$ to $b_i$ in $G$ passes through $r$. The path $t\to r\to b_i$ then gives $\idom_t(b_i)=r$, where the subscript denotes the root. If $x_{ij}=1$, the path $t\to a_j\to b_i$ is internally vertex-disjoint from $t\to r\to b_i$, so $\idom_t(b_i)=t$. The tree reveals all row ORs and hence $f(x)$ without further queries. The simulation and Lemma~\ref{lem:rowlower} give the quantum bound.

For the classical bound, compare the all-zero input with the input whose only $1$ is at $(i,j)$. The counts in~\eqref{eq:count} differ by one. Run the algorithm on both inputs with the same random bits. By the union bound, both runs are correct with probability at least $1/3$. On this event their answers differ. The transcripts agree until a query reads a position depending on $x_{ij}$. Thus on the all-zero input the probability of querying such a position is at least $1/3$ for each $(i,j)$. Each position depends on at most one bit, so the expected number of queries is at least $kd/3=\Omega(m)$. A certificate gives the count without further input queries.
\end{proof}

\subsection{Fixed adjacency arrays for the reduction}
\label{app:array-slots}
The degrees must not disclose which rows are zero. For each pair $(i,j)$, let $U_{ij}$ be $b_i$ when $x_{ij}=1$ and $c_i$ otherwise. Let $V_{ij}$ be the other vertex of $\{b_i,c_i\}$. Likewise let $P_{ij}$ be $a_j$ when $x_{ij}=1$ and $z_j$ otherwise, and let $R_{ij}$ be the other vertex of $\{a_j,z_j\}$. Use the following fixed slot orders:
\begin{center}
\begin{tabular}{@{}lll@{}}
\toprule
Vertex & Outgoing array & Incoming array\\
\midrule
$t$ & $a_1,\ldots,a_d,r$ & $a_1,\ldots,a_d,b_1,\ldots,b_k,r$\\
$a_j$ & $t,U_{1j},\ldots,U_{kj},r$ & $t,r$\\
$z_j$ & $V_{1j},\ldots,V_{kj},r$ & $r$\\
$b_i$ & $t,r$ & $P_{i1},\ldots,P_{id},r$\\
$c_i$ & $r$ & $R_{i1},\ldots,R_{id},r$\\
$r$ & all other vertices & all other vertices\\
\bottomrule
\end{tabular}
\end{center}
For $r$, list all other vertices in any fixed order. Every list length is independent of $x$. Each position either gives a fixed endpoint or depends on one specified bit. A reversible simulator queries that bit into an auxiliary register, writes the appropriate endpoint by exclusive-or, and reverses the bit query to clear the auxiliary register. This uses at most two bit queries, including in superpositions of incoming and outgoing positions. Invalid positions and all supplied degrees are independent of the input.

\section{Combining sensitivity answers across original components}
\label{app:queries}
A failure affects at most one original SCC. Store each vertex's original component, the number of original components, and their sizes. The new total count is the original count minus one plus the count returned for the affected component. To answer smallest- and largest-size queries, store the two smallest and the two largest distinct original component sizes, with their multiplicities. These records determine the extreme size among unaffected components in constant time. Combine it with the extreme size among nonempty components produced by the failure. If no vertices survive, define both extreme sizes to be zero.

Vertices in distinct original components remain separated. For two vertices in the same original component, a failure elsewhere leaves their answer unchanged. For a failure inside that component, use its GIP query. To report a full partition, report the affected partition and copy all unaffected components, in $O(n)$ total time. An edge between original components also leaves every answer unchanged. Only $O(n)$ edges belong to $C$, so their records and the default no-failure answer give an $O(n)$-space representation for original-edge queries.

\section{Dominator and bridge witnesses}
\subsection{Preserving the dominator tree}
\label{app:dom-proof}
\begin{proof}[Proof of Proposition~\ref{prop:gip}(a) for the witnesses of Theorem~\ref{thm:dommasked}]
Assume that the dominator algorithm runs correctly on $F=G[K]$. Let $F'$ be the spanning subgraph of $F$ containing exactly the DFS-tree edges and the selected incoming edge returned for each nonroot vertex. Thus $F'$ has the same vertex set $K$ and root $r$ as $F$. We show that deleting the other edges leaves its dominator tree unchanged.

First, $F'$ retains every edge that first discovered a vertex in the original DFS. Using the neighbour order realised by that DFS, restricted to retained edges, therefore produces the same DFS tree $T$ and preorder $\pi$.

For a nonroot vertex $u$, let $s_F(u)$ and $s_{F'}(u)$ be the preorder numbers of its semidominators in $F$ and $F'$, respectively. Both numbers use this common preorder $\pi$. We prove $s_{F'}(w)=s_F(w)$ in decreasing order of $\pi(w)$.

Suppose equality already holds for every $u$ with $\pi(u)>\pi(w)$. At the first step, no vertex has a higher preorder, so no earlier equality is needed. Let $(v,w)$ be the selected edge retained for $w$. If $\pi(v)<\pi(w)$, its candidate value in~\eqref{eq:dom-candidate} is the unchanged number $\pi(v)$. Otherwise, that value depends only on $T$ and the semidominator numbers covered by the induction assumption. In either case, the retained edge still has value $s_F(w)$ in $F'$. Taking the minimum over the incoming edges of $F'$ in~\eqref{eq:dom-semi} gives $s_{F'}(w)\le s_F(w)$.

For the reverse inequality, every path in $F'$ is also a path in $F$. Deleting edges cannot introduce a semidominator path starting at a smaller preorder number. Hence $s_{F'}(w)\ge s_F(w)$, which completes the induction. The two graphs now have identical semidominator numbers and the same DFS tree. Applying~\eqref{eq:dom-recover} with the same tie rule gives identical immediate dominators.
\end{proof}

\subsection{The rooted-bridge criterion}
\label{app:bridge-criterion}
We verify the classical criterion used in Section~\ref{sec:assembly}~\cite[Algorithm 1, Case 3]{gt}. Let $v$ be a nonroot vertex. Recall that $D(v)$ is the set of descendants of $v$ in the dominator tree, including $v$, and that $A_v$ contains the edges entering $v$ from outside $D(v)$. An edge entering $v$ is a rooted bridge if and only if it is the unique member of $A_v$.

Every root-to-$v$ path without repeated vertices enters $v$ from outside $D(v)$. Thus $A_v$ is nonempty, and a unique member lies on every such path.

Conversely, for each $(x,v)\in A_v$, a root-to-$x$ path avoids $v$. Appending $(x,v)$ reaches $v$ without any other incoming edge of $v$. If $A_v$ has two members, each incoming edge can therefore be avoided.

Finally, avoiding an edge entering $v$ on a root-to-$v$ path lets us replace the prefix of any path in the graph that starts at $r$ and uses that edge. The edge is then not a rooted bridge.

A depth-first traversal of the explicit tree $D$ assigns each vertex an entry time when first visited and an exit time after its descendants have been visited. A vertex $x$ lies in $D(v)$ exactly when its entry time lies between the entry and exit times of $v$. These stored times give a constant-time membership test. The traversal takes $O(|K_0|)$ time.
\end{document}